\documentclass[11pt]{article}

\usepackage[utf8]{inputenc}
\usepackage[T1]{fontenc}
\usepackage{lmodern}
\usepackage[a4paper,margin=2.5cm]{geometry}
\usepackage{amsmath,amssymb,amsthm,mathtools}
\usepackage{enumitem}
\usepackage[colorlinks=true,linkcolor=blue,citecolor=blue,urlcolor=blue]{hyperref}

\newtheorem{theorem}{Theorem}
\newtheorem{proposition}[theorem]{Proposition}
\newtheorem{lemma}[theorem]{Lemma}
\newtheorem{corollary}[theorem]{Corollary}
\theoremstyle{definition}
\newtheorem{definition}[theorem]{Definition}
\theoremstyle{remark}
\newtheorem{remark}[theorem]{Remark}

\newcommand{\R}{\mathbb{R}}
\newcommand{\N}{\mathbb{N}}
\newcommand{\Tr}{\operatorname{Tr}}
\newcommand{\spec}{\operatorname{spec}}
\newcommand{\dom}{\operatorname{dom}}
\newcommand{\cH}{\mathcal{H}}
\newcommand{\cS}{\mathcal{S}}
\newcommand{\cW}{\mathcal{W}}
\newcommand{\cI}{\mathcal{I}}
\newcommand{\eps}{\varepsilon}
\newcommand{\Lam}{\Lambda_W}

\title{A convex universal functional for Gross--Oliveira--Kohn ensemble\\
density functional theory: duality, lower semicontinuity\\ and Kohn--Sham scheme}

\author{Guillaume Grente\thanks{IRMA, CNRS / Universit\'e de Strasbourg, F-67000 Strasbourg, France,
and IRIMAS, Universit\'e de Haute-Alsace, F-68000 Mulhouse, France.
E-mail: \texttt{guillaume.grente@ac-strasbourg.fr}}
\and Zakaria Belhachmi\thanks{IRIMAS, Universit\'e de Haute-Alsace, F-68000 Mulhouse, France.
E-mail: \texttt{zakaria.belhachmi@uha.fr}}}

\date{december 9, 2026}

\begin{document}
\maketitle

\begin{abstract}
Density functional theory (DFT) for ground states rests on Lieb's convex formulation, in which the
ground-state energy and a convex, lower semicontinuous universal functional are Legendre--Fenchel
conjugate to each other; the Kohn--Sham scheme and many other results in this theory follow from this duality.
For neutral excitations, the Gross--Oliveira--Kohn (GOK) ensemble formulation leads, through a
constrained search over wavefunctions, to a universal functional which is not convex. In this paper
we work in Lieb's framework for $N$ electrons in $\R^3$ with Coulomb repulsion. We replace the GOK
ensembles by the convex set $\Lam$ of $N$-electron states whose spectrum is majorized by the weight
vector $W$, show that this does not change the ensemble energy, and study the resulting universal
functional $F^W$. We prove that $F^W$ is convex, weakly lower semicontinuous in $L^1$, that the
infimum defining it is attained, and that its domain is the full set of $N$-representable densities.
We then obtain the duality $F^W=(E^W)^*$ with the GOK ensemble energy $E^W$, the joint convexity of
$(W,\rho)\mapsto F^W(\rho)$, and a monotonicity property under majorization of the weights. Finally,
we discuss the corresponding ensemble Kohn--Sham scheme.
\end{abstract}



\section{Introduction}

The Gross--Oliveira--Kohn (GOK) variational principle
\cite{Theophilou1979,GOK1988a,GOK1988b} states that, for weights
$w_1\ge w_2\ge\dots\ge w_M>0$ summing to one, the weighted sum
$\sum_{j=1}^M w_jE_j(v)$ of the $M$ lowest energy levels of an electronic Hamiltonian $H_v$ is the
minimum of $\sum_j w_j\langle\phi_j,H_v\phi_j\rangle$ over orthonormal families
$(\phi_1,\dots,\phi_M)$. Through a constrained search \cite{Levy1979,Lieb1983}, this gives a
universal density functional $\widetilde F^W$ and the ensemble energy is recovered as
\begin{equation}\label{eq:GOK-intro}
 \sum_{j=1}^M w_jE_j(v)=\inf_\rho\Big\{\widetilde F^W(\rho)+\int_{\R^3}v\rho\Big\}.
\end{equation}
Unfortunately the functional $\widetilde F^W$ is not convex. The same was true, in the ground-state case, of the
Levy--Lieb functional obtained from wavefunctions; Lieb showed \cite{Lieb1983} that working with
mixed states instead yields a convex and lower semicontinuous functional, which is the Legendre--Fenchel conjugate
to the ground-state energy. This duality is the starting point of most rigorous results in DFT,
including the Kohn--Sham scheme and its regularized versions \cite{Kvaal2014,LLS2019}. For
equi-ensembles ($w_j=1/M$), Lieb also observed that the GOK energy is the minimum of
$\Tr(H_v\Gamma)$ over states $\Gamma$ whose eigenvalues do not exceed $1/M$ \cite{Lieb1983}.

\paragraph{Related work.}
For a finite-dimensional one-particle space, the convex hull of the set of $N$-particle states with
spectrum $W$ is exactly the set of states whose spectrum is majorized by $W$
\cite[Thm.~12]{LCLS2021}. Schilling and Pittalis \cite{SchillingPittalis2021}, and Liebert et
al.~\cite{LCLS2021,LiebertSchilling2023}, used this exact convex relaxation to build a reduced
density matrix functional theory for excited states ($\boldsymbol w$-RDMFT), and showed that on a
lattice the domain of the relaxed GOK functional is restricted by generalized exclusion principle
constraints \cite[Sec.~VII]{LCLS2021}. Borgoo, Teale and Helgaker defined the universal ensemble
functional as the convex conjugate of the ensemble energy and evaluated it numerically from full-CI
densities \cite{Borgoo2015}. We refer to \cite{Cernatic2022} for a review of GOK and $N$-centered
ensemble DFT.

The difficulties addressed here are those of the infinite-dimensional setting, which do not arise
for a finite one-particle space: the closedness of $\Lam$ requires a tightness argument, since
weak-$*$ limits of states may lose mass at infinity; the lower semicontinuity of $F^W$ has to be
established in the non-reflexive space $X=L^1\cap L^3$, where no compactness is available a priori;
and the identification of the domain requires, for every density, arbitrarily many orthonormal
orbitals with the same density and finite kinetic energy, which we obtain from the construction of
Harriman and Lieb. The resulting picture differs from the lattice one: the weights restrict the
domain of the functional on a lattice, but not in the continuum.

\paragraph{Contributions.}
The present paper carries out this program in Lieb's setting: $N$ electrons in $\R^3$ with Coulomb
repulsion, densities in $X=L^1\cap L^3$ and potentials in $X^*=L^{3/2}+L^\infty$, for arbitrary
ordered weights. Our main results are:
\begin{enumerate}[label=(\roman*)]
 \item the set $\Lam$ of states with spectrum majorized by $W$ is convex and closed under weak-$*$
 limits that preserve the trace, and the GOK energy is the infimum of $\Tr(H_v\Gamma)$ over $\Lam$
 (Lemma~\ref{lem:convex}, Theorem~\ref{thm:variational});
 \item the universal functional $F^W$ built on $\Lam$ is convex, weakly lower semicontinuous in
 $L^1$, the infimum defining it is attained, and its domain is the set of all $N$-representable
 densities (Propositions~\ref{prop:domain}, \ref{prop:convex}, Theorem~\ref{thm:lsc}); in contrast
 with the lattice case, no exclusion-type constraint appears in the continuum;
 \item the duality $F^W=(E^W)^*$, i.e.\ an explicit expression of $F^W$ as the convex conjugate of the
 ensemble energy (Theorem~\ref{thm:duality}), together with the joint convexity of
 $(W,\rho)\mapsto F^W(\rho)$ and a monotonicity property under majorization
 (Proposition~\ref{prop:convex}, Corollary~\ref{cor:joint});
 \item a rigorous formulation of the corresponding ensemble Kohn--Sham functional and a discussion
 of the self-consistent field scheme (Section~\ref{sec:KS}).
\end{enumerate}

\section{Setting and the GOK variational principle}\label{sec:setting}

Fix an integer $N\ge1$. To simplify notation we ignore spin; including it only changes the
one-particle space $L^2(\R^3)$ into $L^2(\R^3\times\{\uparrow,\downarrow\})$. The $N$-electron space
is $\cH_N=\bigwedge_{i=1}^N L^2(\R^3)$. We consider
\begin{equation}
 H_0=K+W_{ee},\qquad K=-\sum_{i=1}^N\Delta_{x_i},\qquad
 W_{ee}=\sum_{1\le i<j\le N}\frac{1}{|x_i-x_j|},\qquad
 H_v=H_0+\sum_{i=1}^N v(x_i),
\end{equation}
with $v\in X^*:=L^{3/2}(\R^3)+L^\infty(\R^3)$. The operator $H_v$ is defined as a self-adjoint
operator bounded from below, with form domain $\cH_N\cap H^1(\R^{3N})$ (Remark~\ref{rem:KLMN}).

\begin{remark}[Definition of $H_v$]\label{rem:KLMN}
The operators $W_{ee}$ and $V=\sum_iv(x_i)$ are not bounded, but they are controlled by the kinetic
energy: for every $\eps>0$ there is $C_\eps$ such that
\begin{equation*}
 |\langle\psi,W_{ee}\psi\rangle|+|\langle\psi,V\psi\rangle|
 \le\eps\,\langle\psi,K\psi\rangle+C_\eps\|\psi\|^2
 \qquad\text{for all }\psi\in\cH_N\cap H^1(\R^{3N}).
\end{equation*}
For $W_{ee}$ this follows from Hardy's inequality $\int_{\R^3}|\psi|^2/|x|^2\le4\int_{\R^3}|\nabla\psi|^2$,
together with $1/r\le\eps/r^2+1/(4\eps)$. For $V$, one writes $v=v_1+v_2$ with
$\|v_1\|_{L^{3/2}}$ arbitrarily small, which is possible for every $v\in L^{3/2}+L^\infty$, and
$v_2\in L^\infty$; H\"older's and Sobolev's inequalities then give
$\int|v_1||\psi|^2\le C\,\|v_1\|_{L^{3/2}}\,\|\nabla\psi\|^2_{L^2}$ in each variable, where $C$ is the
Sobolev constant. By the KLMN theorem~\cite[Thm.~X.17]{ReedSimon2}, the quadratic form of
$K+W_{ee}+V$ is then closed and bounded from below on $\cH_N\cap H^1(\R^{3N})$, and it defines a
unique self-adjoint operator $H_v$, bounded from below, with this form domain.
\end{remark}

\paragraph{States and densities.}
A state is an operator $\Gamma=\Gamma^*\ge0$ on $\cH_N$ with $\Tr\Gamma=1$ and $\Tr(K\Gamma)<\infty$.
We write $\cS_N$ for the set of states and
$\Gamma=\sum_{i\ge1}\lambda_i(\Gamma)\,|\phi_i\rangle\langle\phi_i|$ for a spectral decomposition, with
$\lambda_1(\Gamma)\ge\lambda_2(\Gamma)\ge\dots\ge0$ repeated according to multiplicity (and completed
by zeros if $\Gamma$ has finite rank). The density $\rho_\Gamma$ is defined by
$\int f\rho_\Gamma=\Tr\big(\Gamma\sum_i f(x_i)\big)$ for $f\in L^\infty(\R^3)$; one has
$\int\rho_\Gamma=N$ and, by the Hoffmann-Ostenhof inequality \cite{HoffmannOstenhof1977},
$\sqrt{\rho_\Gamma}\in H^1(\R^3)$, hence $\rho_\Gamma\in X:=L^1(\R^3)\cap L^3(\R^3)$. For $\Gamma\in\cS_N$,
$\Tr(H_v\Gamma)=\sum_i\lambda_i\langle\phi_i,H_v\phi_i\rangle$ is finite and
$\Tr(H_v\Gamma)=\Tr(H_0\Gamma)+\int v\rho_\Gamma$. We denote by
\begin{equation}
 \cI_N=\Big\{\rho\ge0:\ \sqrt\rho\in H^1(\R^3),\ \int_{\R^3}\rho=N\Big\}
\end{equation}
the set of $N$-representable densities \cite{Lieb1983}.

\paragraph{Energy levels.}
Let $\mu_1(v)\le\mu_2(v)\le\dots$ be the min-max values of $H_v$,
\begin{equation}
 \mu_k(v)=\inf_{\substack{V\subset\cH_N\cap H^1\\ \dim V=k}}\ \max_{\psi\in V,\ \|\psi\|=1}\langle\psi,H_v\psi\rangle .
\end{equation}
They are the eigenvalues of $H_v$ below its essential spectrum, counted with multiplicity, and equal
the bottom of the essential spectrum when there are fewer than $k$ such eigenvalues
\cite[Thm.~XIII.1]{ReedSimon4}. In what follows, we use two classical facts.
\begin{itemize}
 \item (Ky Fan's principle \cite{KyFan1949}.) For every orthonormal family $\phi_1,\dots,\phi_k$ in
 the form domain,
 \begin{equation}\label{eq:KyFan-H}
 \sum_{i=1}^k\langle\phi_i,H_v\phi_i\rangle\ \ge\ \sum_{j=1}^k\mu_j(v).
 \end{equation}
 \item For every $\eps>0$ there exist orthonormal $\psi_1,\dots,\psi_M$ in the form domain with
 $\langle\psi_i,H_v\psi_j\rangle=e_j\,\delta_{ij}$ and $e_j\le\mu_j(v)+\eps$ (a consequence of the
 spectral theorem).
\end{itemize}

\paragraph{Weights and ensemble energy.}
Let
\begin{equation}
 \cW_M=\Big\{W=(w_1,\dots,w_M)\in\R^M:\ w_1\ge\dots\ge w_M>0,\ \sum_{j=1}^Mw_j=1\Big\},
\end{equation}
and extend $W$ by $w_j=0$ for $j>M$. Write $W_k=\sum_{j\le k}w_j$ for the partial sums. The GOK
ensemble energy is
\begin{equation}\label{eq:EW}
 E^W(v)=\sum_{j=1}^Mw_j\,\mu_j(v).
\end{equation}
The GOK principle \cite{GOK1988a} states that $E^W(v)$ is the infimum of
$\sum_jw_j\langle\phi_j,H_v\phi_j\rangle$ over orthonormal families; it also follows from
Theorem~\ref{thm:variational} below applied to the rank-$M$ states
$\sum_jw_j|\phi_j\rangle\langle\phi_j|$. The constrained-search functional $\widetilde F^W$ of
\eqref{eq:GOK-intro}, built on such orthonormal families with the density constraint
$\sum_jw_j\rho_{\phi_j}=\rho$, is not convex in general.

\section{The convex set \texorpdfstring{$\Lam$}{Lambda\_W} and the variational principle}
\label{sec:Lambda}

\begin{definition}\label{def:Lambda}
For $W\in\cW_M$, let
\begin{equation}\label{eq:Lambda}
 \Lam=\Big\{\Gamma\in\cS_N:\ \sum_{j=1}^k\lambda_j(\Gamma)\le W_k\ \text{ for } 1\le k\le M-1\Big\}.
\end{equation}
\end{definition}

Since $W_k=1$ for $k\ge M$ and $\Tr\Gamma=1$, $\Gamma\in\Lam$ if and only if $\spec(\Gamma)$ is
majorized by $W$, written $\spec(\Gamma)\prec W$. For $W=(1/M,\dots,1/M)$, $\Lam$ is the set of
states with $\lambda_1(\Gamma)\le1/M$, which is Lieb's equi-ensemble set \cite{Lieb1983}. In finite
dimension, $\Lam$ is the convex hull of the set of states with spectrum exactly $W$
\cite[Thm.~12]{LCLS2021}. More generally, $\Lambda_{W}\subset\Lambda_{W'}$ whenever $W\prec W'$, and
$\Lambda_{(1)}=\cS_N$ (case $M=1$).

\begin{lemma}[Convexity and closedness]\label{lem:convex}
For $k\ge1$, the map $\Gamma\mapsto S_k(\Gamma):=\sum_{j\le k}\lambda_j(\Gamma)$ satisfies
\begin{equation}\label{eq:KyFan-sup}
 S_k(\Gamma)=\sup\big\{\Tr(P\Gamma):\ P \text{ orthogonal projection of rank } k\big\}.
\end{equation}
Consequently:
\begin{enumerate}[label=(\alph*)]
 \item $\Lam$ is convex;
 \item if $\Gamma_n\in\Lam$ and $\Gamma_n\to\Gamma$ weakly-$*$ in the trace class (i.e.\
 $\Tr(\Gamma_nA)\to\Tr(\Gamma A)$ for every compact operator $A$), with $\Gamma\in\cS_N$ (in particular
 $\Tr\Gamma=1$), then $\Gamma\in\Lam$.
\end{enumerate}
\end{lemma}

\begin{proof}
Formula \eqref{eq:KyFan-sup} is simply Ky Fan's maximum principle \cite{KyFan1949}; it holds for positive
trace-class operators by restricting to finite-dimensional subspaces. (a) $S_k$ is a supremum of
linear functions of $\Gamma$, hence convex, so each constraint in \eqref{eq:Lambda} defines a convex
set; in particular $\cS_N$ is convex. (b) For a projection $P$ of finite rank, $\Tr(P\Gamma_n)\to\Tr(P\Gamma)$, so
$\Tr(P\Gamma)\le W_k$ for every rank-$k$ projection and, by \eqref{eq:KyFan-sup},
$S_k(\Gamma)\le W_k$.
\end{proof}

\begin{theorem}[Variational principle on $\Lam$]\label{thm:variational}
For every $v\in X^*$ and $W\in\cW_M$,
\begin{equation}\label{eq:variational}
 E^W(v)=\inf_{\Gamma\in\Lam}\Tr(H_v\Gamma).
\end{equation}
\end{theorem}

\begin{proof}
\emph{Upper bound.} Let $\eps>0$ and $\psi_1,\dots,\psi_M$ be as in Section~\ref{sec:setting}. The
state $\Gamma=\sum_jw_j|\psi_j\rangle\langle\psi_j|$ has spectrum $W$, so $\Gamma\in\Lam$, and
$\Tr(H_v\Gamma)=\sum_jw_je_j\le E^W(v)+\eps$.

\emph{Lower bound.} Let $C$ be such that $H_v\ge-C$ and set $a_i=\langle\phi_i,(H_v+C)\phi_i\rangle\ge0$,
$m_j=\mu_j(v)+C\ge0$, where $\Gamma=\sum_i\lambda_i|\phi_i\rangle\langle\phi_i|\in\Lam$. Since
$\lambda_i=\sum_{k\ge i}(\lambda_k-\lambda_{k+1})$ with nonnegative terms, Tonelli's theorem and
\eqref{eq:KyFan-H} give
\begin{equation}
 \Tr\big((H_v+C)\Gamma\big)=\sum_i\lambda_ia_i
 =\sum_{k\ge1}(\lambda_k-\lambda_{k+1})\sum_{i\le k}a_i
 \ \ge\ \sum_{k\ge1}(\lambda_k-\lambda_{k+1})\sum_{j\le k}m_j=\sum_j\lambda_jm_j .
\end{equation}
Let $\Lambda_k=\sum_{j\le k}\lambda_j$ and fix an integer $L\ge M$. Since $(m_j)$ is nondecreasing,
$\sum_{j>L}\lambda_jm_j\ge(1-\Lambda_L)m_L$. Summation by parts then yields, using $W_L=1$,
\begin{align}
 \sum_j\lambda_jm_j-\sum_{j\le M}w_jm_j
 &\ge\sum_{j\le L}(\lambda_j-w_j)m_j+(1-\Lambda_L)m_L\\
 &=\sum_{k=1}^{L-1}(\Lambda_k-W_k)(m_k-m_{k+1})+(\Lambda_L-W_L)m_L+(1-\Lambda_L)m_L\\
 &=\sum_{k=1}^{L-1}(\Lambda_k-W_k)(m_k-m_{k+1})\ \ge\ 0,
\end{align}
because $\Lambda_k\le W_k$ (definition of $\Lam$) and $m_k\le m_{k+1}$. Since
$\Tr\Gamma=\sum_jw_j=1$, the constant $C$ cancels and $\Tr(H_v\Gamma)\ge E^W(v)$.
\end{proof}

\begin{remark}
The set of ensembles $\sum_jw_j\Gamma_j$, where the states $\Gamma_j\in\cS_N$ have mutually
orthogonal ranges, lies between the GOK ensembles and $\Lam$ and gives the same energy, but it is
not convex.
\end{remark}

\section{The universal functional}\label{sec:functional}

\begin{definition}
For $W\in\cW_M$ and $\rho\in X$, let
\begin{equation}\label{eq:FW}
 F^W(\rho)=\inf\big\{\Tr(H_0\Gamma):\ \Gamma\in\Lam,\ \rho_\Gamma=\rho\big\},
\end{equation}
with $F^W(\rho)=+\infty$ if no such $\Gamma$ exists.
\end{definition}

By Theorem~\ref{thm:variational} and $\Tr(H_v\Gamma)=\Tr(H_0\Gamma)+\int v\rho_\Gamma$,
\begin{equation}\label{eq:E-inf}
 E^W(v)=\inf_{\rho\in X}\Big\{F^W(\rho)+\int_{\R^3}v\rho\Big\}\qquad\text{for all }v\in X^*.
\end{equation}

\begin{proposition}[Domain]\label{prop:domain}
For every $W\in\cW_M$, $\dom F^W:=\{F^W<\infty\}=\cI_N$.
\end{proposition}

\begin{proof}
If $F^W(\rho)<\infty$, then $\rho=\rho_\Gamma$ for some $\Gamma\in\cS_N$ and $\rho\in\cI_N$ by the
Hoffmann-Ostenhof inequality. Conversely, let $\rho\in\cI_N$. The construction of Harriman
\cite{Harriman1981}, in the form used by Lieb \cite[Thm.~1.2]{Lieb1983}, goes as follows. Let
$h(x_1)=\int_{\R^2}\rho(x_1,x_2,x_3)\,dx_2\,dx_3$, $f(x)=\frac{2\pi}{N}\int_{-\infty}^{x_1}h(s)\,ds$
and $\varphi_k=\sqrt{\rho/N}\,e^{ikf}$, $k\in\mathbb Z$. Then $|\varphi_k|^2=\rho/N$ and, since
$\partial_1f=2\pi h/N$, the change of variables $\theta=f(x)$ gives
$\langle\varphi_k,\varphi_l\rangle=\frac1{2\pi}\int_0^{2\pi}e^{i(l-k)\theta}\,d\theta=\delta_{kl}$.
Moreover $|h'|\le2\int_{\R^2}\sqrt\rho\,|\partial_1\sqrt\rho|\,dx_2\,dx_3$, so by Cauchy--Schwarz
$\|h\|_\infty\le\frac12\|h'\|_{L^1}\le\sqrt N\,\|\nabla\sqrt\rho\|_2$. Hence $f$ is Lipschitz,
$\varphi_k\in H^1(\R^3)$ and, as the real and imaginary parts of
$e^{-ikf}\nabla\varphi_k=\nabla\sqrt{\rho/N}+ik\sqrt{\rho/N}\,\nabla f$ are orthogonal,
\begin{equation}\label{eq:Tk}
 \|\nabla\varphi_k\|_2^2=\frac1N\|\nabla\sqrt\rho\|_2^2+\frac{4\pi^2k^2}{N^3}\int_{\R}h^3\,dx_1
 \le\frac{1+4\pi^2k^2}{N}\,\|\nabla\sqrt\rho\|_2^2\qquad\text{for every }k\in\mathbb Z,
\end{equation}
where we used $\int h^3\le\|h\|_\infty^2\int h=N\|h\|_\infty^2$.
For $j=1,\dots,M$ let $\mathcal K_j=\{0,\dots,N-2\}\cup\{N-2+j\}$ (so $\mathcal K_j=\{j-1\}$ if
$N=1$) and let $\Psi_j$ be the Slater determinant of $(\varphi_k)_{k\in\mathcal K_j}$. The sets
$\mathcal K_j$ are distinct and have $N$ elements, so $(\Psi_j)$ is orthonormal, each $\Psi_j$ has
density $\sum_{k\in\mathcal K_j}|\varphi_k|^2=\rho$ and kinetic energy
$\sum_{k\in\mathcal K_j}\|\nabla\varphi_k\|_2^2<\infty$ by \eqref{eq:Tk}. The state
$\Gamma=\sum_jw_j|\Psi_j\rangle\langle\Psi_j|$ has spectrum $W$, so $\Gamma\in\Lam$, $\rho_\Gamma=\rho$,
and $\Tr(H_0\Gamma)<\infty$ since $W_{ee}\le C(K+1)$ (in the form sense) by Hardy's inequality.
\end{proof}

\begin{remark}
On a finite lattice, the domain of the relaxed GOK functional is restricted by generalized exclusion
principle constraints \cite[Sec.~VII]{LCLS2021}. Proposition~\ref{prop:domain} shows that no such
restriction occurs in the continuum: the weights only enter through the value of $F^W$.
For instance, for the symmetric two-site Hubbard model with two electrons in the singlet sector
(three states, of site-occupation differences $n_1-n_2=2,0,-2$ in the limit of a strongly tilted
potential) and weights $W=(w_1,w_2,w_3)\in\cW_3$, the domain of the relaxed functional is
$\{|n_1-n_2|\le2(w_1-w_3)\}$, a strict subset of $[-2,2]$, reduced to $\{0\}$ for the
equi-ensemble.
\end{remark}

\begin{proposition}[Convexity and comparison]\label{prop:convex}
$F^W$ is convex on $X$. Moreover, if $W\prec W'$ then $F^{W'}\le F^W$; in particular
$F_{\rm L}\le F^W$, where $F_{\rm L}=F^{(1)}$ is Lieb's functional \cite{Lieb1983}.
\end{proposition}

\begin{proof}
If $\Gamma_1,\Gamma_2\in\Lam$ with $\rho_{\Gamma_i}=\rho_i$ and $t\in[0,1]$, then
$t\Gamma_1+(1-t)\Gamma_2\in\Lam$ by Lemma~\ref{lem:convex}, its density is $t\rho_1+(1-t)\rho_2$,
and $\Gamma\mapsto\Tr(H_0\Gamma)$ is affine. Taking infima gives convexity. The comparison follows
from $\Lambda_W\subset\Lambda_{W'}$.
\end{proof}

\begin{theorem}[Lower semicontinuity and existence of a minimizer]\label{thm:lsc}
Let $(\rho_n)\subset X$ converge weakly in $L^1(\R^3)$ to $\rho$, with
$\liminf_nF^W(\rho_n)<\infty$. Then there exists $\Gamma\in\Lam$ with $\rho_\Gamma=\rho$ and
\begin{equation}
 \Tr(H_0\Gamma)\le\liminf_{n\to\infty}F^W(\rho_n).
\end{equation}
Consequently:
\begin{enumerate}[label=(\alph*)]
 \item $F^W$ is weakly lower semicontinuous in $L^1$, hence lower semicontinuous on $X$;
 \item for every $\rho\in\cI_N$ the infimum in \eqref{eq:FW} is a minimum.
\end{enumerate}
\end{theorem}

\begin{proof}
Let $h=H_0+1\ge K+1\ge1$; then $\|(K+1)^{1/2}h^{-1/2}\|\le1$. Extracting a subsequence, we may
assume $F^W(\rho_n)\to\ell:=\liminf F^W(\rho_n)<\infty$, and choose $\Gamma_n\in\Lam$ with
$\rho_{\Gamma_n}=\rho_n$ and $\Tr(H_0\Gamma_n)\le F^W(\rho_n)+1/n$.

\emph{Step 1: weak-$*$ limit.} The operators $y_n=h^{1/2}\Gamma_nh^{1/2}\ge0$ satisfy
$\Tr y_n=\Tr(H_0\Gamma_n)+1$, which is bounded. Since the trace class is the dual of the
(separable) space of compact operators, after extraction $y_n\to y\ge0$ weakly-$*$, and
$\Tr y\le\liminf\Tr y_n=\ell+1$. Let $\Gamma=h^{-1/2}yh^{-1/2}\ge0$, then for every compact operator $A$,
$h^{-1/2}Ah^{-1/2}$ is compact, so $\Tr(\Gamma_nA)=\Tr(y_nh^{-1/2}Ah^{-1/2})\to\Tr(\Gamma A)$: thus
$\Gamma_n\to\Gamma$ weakly-$*$, $\Gamma$ acts on $\cH_N$, and $\Tr(H_0\Gamma)=\Tr y-\Tr\Gamma$. We show
below that $\Tr\Gamma=1$, which gives $\Tr(H_0\Gamma)\le\ell$.

\emph{Step 2: (local) compactness.} Let $\chi_R$ be the multiplication operator by the indicator of
$\{|x_i|\le R \text{ for all } i\}$. By the Rellich--Kondrachov theorem,
$\chi_R(K+1)^{-1/2}$ is compact, hence so is $\chi_Rh^{-1/2}=\chi_R(K+1)^{-1/2}\,(K+1)^{1/2}h^{-1/2}$.
For every bounded operator $B$, $h^{-1/2}\chi_RB\chi_Rh^{-1/2}$ is therefore compact, and
\begin{equation}\label{eq:loc}
 \Tr(\Gamma_n\chi_RB\chi_R)\longrightarrow\Tr(\Gamma\chi_RB\chi_R).
\end{equation}

\emph{Step 3: tightness and trace.} A weakly convergent sequence in $L^1(\R^3)$ is uniformly
integrable and tight (Dunford--Pettis theorem). Hence for every $\eps>0$ there is $R$ with
$\int_{|x|>R}\rho_n<\eps$ for all $n$. Since $1-\chi_R\le\sum_i 1_{(|x_i|>R)}$,
\begin{equation}
 \Tr\big(\Gamma_n(1-\chi_R)\big)\le\int_{|x|>R}\rho_n<\eps\qquad\text{for all }n.
\end{equation}
By \eqref{eq:loc} with $B=1$, $\Tr\Gamma\ge\Tr(\Gamma\chi_R)=\lim_n\Tr(\Gamma_n\chi_R)\ge1-\eps$.
Since also $\Tr\Gamma\le\liminf\Tr\Gamma_n=1$, we get $\Tr\Gamma=1$ and $\Tr(\Gamma(1-\chi_R))\le\eps$.

\emph{Step 4: density.} Let $f\in L^\infty(\R^3)$ and $F=\sum_if(x_i)$, so $\|F\|\le N\|f\|_\infty$.
Write $F=\chi_RF\chi_R+(1-\chi_R)F+\chi_RF(1-\chi_R)$. By the Cauchy--Schwarz inequality for the
positive form $(A,B)\mapsto\Tr(\Gamma_nA^*B)$,
\begin{equation}
 \big|\Tr(\Gamma_n(1-\chi_R)F)\big|+\big|\Tr(\Gamma_n\chi_RF(1-\chi_R))\big|
 \le 2N\|f\|_\infty\,\Tr\big(\Gamma_n(1-\chi_R)\big)^{1/2}\le 2N\|f\|_\infty\sqrt\eps,
\end{equation}
and the same bound holds for $\Gamma$. Together with \eqref{eq:loc} for $B=F$, $\eps$ being
arbitrary, this gives
$\int f\rho_n=\Tr(\Gamma_nF)\to\Tr(\Gamma F)=\int f\rho_\Gamma$. Since also $\int f\rho_n\to\int f\rho$,
we obtain $\rho_\Gamma=\rho$.

\emph{Step 5: conclusion.} By Steps 1 and 3, $\Gamma\in\cS_N$ and $\Gamma_n\to\Gamma$ weakly-$*$, so
$\Gamma\in\Lam$ by Lemma~\ref{lem:convex}(b), and $\Tr(H_0\Gamma)\le\ell$. Statement (a) follows,
since norm convergence in $X$ implies weak convergence in $L^1$. For (b), we apply the result to the
constant sequence $\rho_n=\rho$, using Proposition~\ref{prop:domain}.
\end{proof}

\begin{theorem}[Duality]\label{thm:duality}
For every $W\in\cW_M$, the pair $(E^W,F^W)$ satisfies
\begin{equation}\label{eq:duality}
 F^W(\rho)=\sup_{v\in X^*}\Big\{E^W(v)-\int_{\R^3}v\rho\Big\}\quad(\rho\in X),\qquad
 E^W(v)=\inf_{\rho\in X}\Big\{F^W(\rho)+\int_{\R^3}v\rho\Big\}\quad(v\in X^*).
\end{equation}
In other words, $F^W$ is the convex conjugate of $-E^W(-\,\cdot)$, and $E^W$ is concave and upper
semicontinuous on $X^*$.
\end{theorem}

\begin{proof}
The second identity is \eqref{eq:E-inf}; it shows that $E^W$ is an infimum of continuous affine
functions of $v$, hence concave and upper semicontinuous. By Propositions~\ref{prop:domain},
\ref{prop:convex} and Theorem~\ref{thm:lsc}, $F^W:X\to(-\infty,+\infty]$ is proper, convex and lower
semicontinuous, so $F^W=(F^W)^{**}$ by the Fenchel--Moreau theorem. For $u\in X^*$,
$(F^W)^*(u)=\sup_\rho\{\int u\rho-F^W(\rho)\}=-E^W(-u)$ by \eqref{eq:E-inf}. Hence
$F^W(\rho)=\sup_u\{\int u\rho+E^W(-u)\}$, which is the first identity with $v=-u$.
\end{proof}

\begin{corollary}[Dependence on the weights]\label{cor:joint}
The map $(W,\rho)\mapsto F^W(\rho)$ is jointly convex on $\cW_M\times X$.
\end{corollary}

\begin{proof}
For fixed $v$, $(W,\rho)\mapsto E^W(v)-\int v\rho=\sum_jw_j\mu_j(v)-\int v\rho$ is affine. By
\eqref{eq:duality}, $F^W(\rho)$ is a supremum of such functions.
\end{proof}

\begin{remark}
For fixed $v$, the partial derivatives of $E^W(v)$ with respect to the weights, along directions
that stay in $\cW_M$, are differences $\mu_j(v)-\mu_k(v)$ of energy levels. Combined with
\eqref{eq:duality}, Corollary~\ref{cor:joint} gives a convex-analytic framework for the GOK
expression of excitation energies through weight derivatives, and for its relation with
derivative discontinuities \cite{Cernatic2022}. We leave a detailed study of the subdifferential of
$W\mapsto F^W(\rho)$ to future work.
\end{remark}

\begin{corollary}[Minimizers]\label{cor:min}
Let $v\in X^*$. If $\Gamma_*\in\Lam$ minimizes $\Tr(H_v\Gamma)$ on $\Lam$, then $\rho_{\Gamma_*}$
minimizes $F^W(\rho)+\int v\rho$ and $F^W(\rho_{\Gamma_*})=\Tr(H_0\Gamma_*)$. Conversely, if $\rho_*$
minimizes $F^W(\rho)+\int v\rho$, then any $\Gamma_*$ attaining $F^W(\rho_*)$ (which exists by
Theorem~\ref{thm:lsc}) minimizes $\Tr(H_v\Gamma)$ on $\Lam$. In the second case $-v$ belongs to the
subdifferential $\partial F^W(\rho_*)$.
\end{corollary}

\begin{proof}
Both statements follow from \eqref{eq:E-inf} and $\Tr(H_v\Gamma)=\Tr(H_0\Gamma)+\int v\rho_\Gamma$.
The last one is the optimality condition for the convex problem \eqref{eq:E-inf}.
\end{proof}

\section{Ensemble Kohn--Sham scheme}\label{sec:KS}

Replacing $H_0$ by the kinetic energy $K$ does not affect any argument of
Sections~\ref{sec:Lambda}--\ref{sec:functional}. The non-interacting functional
\begin{equation}
 F^W_{\rm s}(\rho)=\inf\big\{\Tr(K\Gamma):\ \Gamma\in\Lam,\ \rho_\Gamma=\rho\big\}
\end{equation}
is therefore convex, weakly lower semicontinuous in $L^1$, has domain $\cI_N$, the infimum is a
minimum, and it is dual to the non-interacting ensemble energy
$E^W_{\rm s}(v)=\inf_{\Gamma\in\Lam}\Tr\big((K+V)\Gamma\big)$.

\begin{remark}[Non-interacting minimizers]
Let $\eps_1\le\eps_2\le\dots$ be the eigenvalues of the one-body operator $-\Delta+v$ below its
essential spectrum. By Theorem~\ref{thm:variational}, when the $M$ lowest $N$-body levels of
$K+V$ are discrete, a minimizer of $\Tr((K+V)\Gamma)$ on $\Lam$ is
$\Gamma=\sum_{j=1}^Mw_j|\Phi_j\rangle\langle\Phi_j|$, where $\Phi_1,\Phi_2,\dots$ are Slater
determinants of one-body eigenfunctions ordered by increasing total energy $\sum_{k\in I_j}\eps_k$,
where $I_j\subset\N$, $|I_j|=N$, is the set of orbitals occupied in $\Phi_j$ (with a choice in case of
degeneracy). The minimization step of the SCF scheme below is
therefore explicit once the one-body problem is solved.
\end{remark}

The ensemble Hartree-exchange-correlation functional is $E^W_{\rm Hxc}=F^W-F^W_{\rm s}$, and is finite on
$\cI_N$. Let $\rho$ be the density of a minimizer for $v$ (Corollary~\ref{cor:min}). If
$E^W_{\rm Hxc}$ is differentiable at $\rho$ with derivative $v^W_{\rm Hxc}[\rho]\in X^*$, then
$-v-v^W_{\rm Hxc}[\rho]\in\partial F^W_{\rm s}(\rho)$, so that $\rho$ is the density of a
non-interacting minimizer for the Kohn--Sham potential
\begin{equation}\label{eq:vKS}
 v_{\rm KS}=v+v^W_{\rm Hxc}[\rho],
\end{equation}
provided this non-interacting problem has a minimizer. 

As in the
ground-state case, neither the differentiability of $E^W_{\rm Hxc}$ nor the non-interacting
$v$-representability of $\rho$ is known in general.

These two difficulties can be removed by a Moreau--Yosida regularization of $F^W$ and $F^W_{\rm s}$,
as done for ground states in \cite{Kvaal2014,Penz2019}: the regularized functionals are
differentiable, the regularized Kohn--Sham potential is always defined, and the exact energy is
recovered from the regularized one. Since $F^W$ and $F^W_{\rm s}$ are convex and lower
semicontinuous, this construction applies on a Hilbert space of densities, after relaxation of the
functionals to $L^2$; on $\R^3$ this relaxation enlarges the domain to sub-normalized densities, as
shown in the companion paper~\cite{GB-Ncentered}, which can be avoided by working on a bounded
domain. We do not pursue it here.

\paragraph{Self-consistent field scheme.} Given an approximation of $E^W_{\rm Hxc}$, the ensemble
density is sought by the iteration:
\begin{enumerate}
 \item choose $\rho_0\in\cI_N$ and a damping parameter $\alpha\in(0,1]$;
 \item until convergence of $(\rho_i)$:
 \begin{enumerate}
 \item $v_{i+1}=v+v^W_{\rm Hxc}[\rho_i]$;
 \item compute a minimizer $\Gamma_{i+1}$ of $\Tr((K+V_{i+1})\Gamma)$ on $\Lam$ (explicit, by the
 remark above);
 \item $\rho_{i+1}=(1-\alpha)\rho_i+\alpha\rho_{\Gamma_{i+1}}$.
 \end{enumerate}
\end{enumerate}
Since $\cI_N$ is convex, the damped update stays in the domain. As for ground states, the undamped
iteration ($\alpha=1$) need not converge; convergence guarantees are available for regularized
versions in finite dimension \cite{Penz2019}.

\paragraph{Approximations.} A practical scheme requires an approximation of $E^W_{\rm Hxc}$. By
analogy with the ground state, one may use the Hartree term together with an ensemble local density
approximation
\begin{equation}
 E^W_{\rm xc}(\rho)\approx\int_{\R^3}\eps^W_{\rm xc}(\rho(r))\,\rho(r)\,dr,\qquad
 \eps^W_{\rm xc}=\eps^W_{\rm x}+\eps^W_{\rm c},
\end{equation}
where the weight dependence of the correlation energy per particle can be extracted from finite
uniform electron gases \cite{Marut2020}. By Proposition~\ref{prop:convex}, $F^W\ge F_{\rm L}$, so
lower bounds on Lieb's functional (Lieb--Thirring, Lieb--Oxford) transfer to $F^W$; a justification
of the ensemble LDA in the spirit of \cite{LLS2019} is left for future work.

\section{Conclusion and perspectives}

We have extended Lieb's convex formulation of DFT to the GOK ensembles of neutral excitations with
arbitrary ordered weights. Replacing GOK ensembles by the convex set of states with spectrum
majorized by the weights leaves the ensemble energy unchanged and yields a universal functional
which is convex, lower semicontinuous, attained, defined on all $N$-representable densities, and
conjugate to the ensemble energy. This functional is moreover jointly convex in the weights and the
density, and the associated Kohn--Sham functional enjoys the same properties.

Several questions remain open: the structure of the subdifferential of $W\mapsto F^W(\rho)$ and its
relation with excitation energies and derivative discontinuities; a Hohenberg--Kohn theorem and the
density of ensemble $v$-representable densities; a Moreau--Yosida regularized ensemble Kohn--Sham
scheme with convergence guarantees; the justification of weight-dependent local density
approximations; the strongly correlated limit of $F^W$, which is expected to lead to a multi-marginal
optimal transport problem \cite{Gould2022}; and the
combination with $N$-centered ensembles describing charged excitations
\cite{SenjeanFromager2018}, whose convex formulation is given in the companion
paper~\cite{GB-Ncentered}. Numerical tests on the Hubbard dimer and on
two-electron systems with doubly excited states will be reported in a forthcoming paper.

\section*{Statements and declarations}

\noindent\textbf{Competing interests.} The authors have no competing interests to declare.

\noindent\textbf{Data availability.} Data sharing is not applicable to this article as no datasets were
generated or analysed during the current study.


\end{document}